\documentclass[%
twocolumn,
amsmath,amssymb,amsfonts,
]{revtex4-1}

\usepackage{graphicx}
\usepackage{dcolumn}
\usepackage{mathtools}
\usepackage{bm}
\usepackage[all]{xy}
\usepackage{xcolor}
\definecolor{darkblue}{rgb}{0.1,0.1,.7}
\usepackage[colorlinks, linkcolor=darkblue, citecolor=darkblue, urlcolor=darkblue]{hyperref} 
\usepackage{dsfont}
\usepackage{subcaption}
\usepackage[utf8]{inputenc}
\usepackage[vcentermath]{youngtab}
\usepackage[normalem]{ulem}
\usepackage{setspace}
\usepackage{amsmath, amssymb, amsthm, float, graphicx}
\usepackage{booktabs}
\usepackage{enumitem}
\usepackage{braket}
\usepackage{simpler-wick}

\newcommand{\dg}{\dagger}
\newcommand{\pa}{\partial}
\newcommand{\Bp}{B'}

\def\beq{\begin{eqnarray}}\def\eeq{\end{eqnarray}}
\def\be{\begin{equation}}\def\ee{\end{equation}}

\def\c{\chi}

\def\thetab{{\bar{\theta}}}

\def\zb{\bar{z}}
\def\Phid{\Phi^\dagger}

\newcommand\vertarrowbox[3][4ex]{%
  \begin{array}[t]{@{}c@{}} #2 \\
  \left\uparrow\vcenter{\hrule height #1}\right.\kern-\nulldelimiterspace\\
  \makebox[0pt]{\scriptsize#3}
  \end{array}%
}

\begin{document}
	
	\preprint{APS/123-QED}
	
	\title{Supersymmetry in the Lowest Landau Level}

	\author{Apratim Kaviraj$^{a}$, Philine van Vliet$^{b,c}$}

	\affiliation{\ 
    $^{a}$Department of Physics, Indian Institute of Technology - Kanpur, Kanpur 208016, India \\
    $^{b}$ Department of Physics and Astronomy, Uppsala University, Box 516, SE-751 20 Uppsala, Sweden \\
    $^{c}$ Laboratoire de Physique, \'Ecole Normale Sup\'erieure, Universit{\'e} PSL, CNRS, Sorbonne Universit{\'e}, Universit{\'e} Paris Cit{\'e}, 24 rue Lhomond, F-75005 Paris, France
	}%

\begin{abstract}
We consider a theory of $d$-dimensional charged particles moving in a background magnetic field and interacting with a disorder potential, and show that it maps onto a supersymmetric (SUSY) theory — a magnetic Parisi–Sourlas theory. This construction is closely related to the Parisi–Sourlas SUSY that emerges at the critical point of random-field disorder models. In the strong magnetic field limit, the model is described by an effective field theory of the lowest Landau levels. Here the SUSY has remarkable consequences: it implies dimensional reduction for a large class of observables. We further extend the analysis to a nonrelativistic version of the charged particle system relevant to the quantum Hall effect. We show the presence of SUSY Ward identities among physical observables, which lead to new types of transport coefficients.
\end{abstract}

\maketitle

Impurities are important components in a physical system and in a quantum field theory they are modeled with a disorder interaction. Disorder has interesting consequences, such as the appearance of exotic phases of matter like spin glasses, or new critical points near a continuous phase transition.
Disorder also plays a crucial role in explaining the integer and fractional quantum Hall effect (QHE). The QHE is fundamentally a charged particle system in a magnetic field and impurities interacting with them lead to quantization of the Hall conductance. Conductance and other transport properties are encoded in correlation functions of conserved currents, and an important problem in fractional QHE to understand how such observables are affected by disorder. In this paper we explore a charged particle theory and show that for a class of disorder there is an emergent supersymmetry (SUSY) under a strong magnetic field. The SUSY has a remarkable property of dimensional reduction in observables, new conserved currents and Ward identities.

A symmetry is emergent if it appears only at low energy scales. In critical systems it can be the feature of an IR fixed point. An interesting example is that of the random field Ising model (RFIM), where a random magnetic field is coupled to the spins of the Ising model \cite{Rychkov:2023rgq}. The disorder (randomness) is \textit{quenched} i.e. it is assumed static compared to the Ising spins. The disorder-averaged observables have a critical point described by a supersymmetric conformal field theory (SCFT). Its existence was conjectured by Parisi and Sourlas \cite{Parisi:1979ka}, hence it is often called a Parisi-Sourlas (PS) SCFT.  A remarkable consequence of SUSY is dimensional reduction (DR): the critical exponents are identical to those of the non-disordered model in two dimensions less. This is summarised in the flowchart below. See \cite{Kaviraj:2020pwv, Kaviraj:2021qii} for a modern take on PS SUSY emergence and \cite{Wiese_2005, Trevisani:2024djr, Ghosh:2025lzb,Brezin1998, Tarjus202510.21468/SciPostPhys.19.1.001, Dey:2026qmp} for related works. 
\begin{align}
\boxed{\text{RFIM}_d}\xrightarrow{\text{RG flow}} &\boxed{ \text{SCFT}_d}\xrightarrow{\text{DR}} \boxed{\text{Ising CFT}_{d-2}} \nonumber\\
&\hspace{1cm}\big\uparrow \, \mbox{\small susy RG flow} \nonumber\\ & \boxed{\text{PS SUSY theory}} \nonumber
\end{align}

The RFIM falls in a broader class of random field (RF) models which can be described as scalar QFTs with a disorder field coupled to the fundamental scalar \cite{PhysRevLett.46.871,Kaviraj:2022bvd}.
All RF models have a critical point where one finds an emergent PS SCFT \cite{Kaviraj:2019tbg}. This CFT is also the IR fixed point of a massive interacting PS SUSY theory whose general form is given by 
\be\label{PS-exact}
S_{\text{PS}}=\int \text{d}^{d|2}y\Big[(\partial_a\Phi)^2+V(\Phi)\Big]\,.
\ee
The superfield $\Phi=\varphi+\theta\bar{\psi}+\thetab\psi+\theta\thetab\omega$ encodes two bosonic scalars $\varphi,\omega$ and two fermionic scalars $\psi,\bar{\psi}$. The number $a$ runs over $d$ spatial and two Grassmann ($\theta,\thetab$) indices. The PS theory has an OSp$(d|2)$ symmetry, i.e. superrotations and supertranslations in this superspace. The form of the interaction $V$ depends on the RF model; it is quartic for the RFIM case, where the RG flow of \eqref{PS-exact} is the SUSY analogue of the usual Wilson-Fisher flow.

We show that a similar phenomenon exists for charged particles (`electron gas')  in a magnetic field with a disorder interaction: their effective, disorder-averaged dynamics at large magnetic field is given by a chiral SUSY theory. 
This is an effective theory of the lowest Landau levels (LLL), which we find to be a special (SUSY LLL) limit of a `magnetic PS theory', a deformed PS theory. 
The emergent SUSY is responsible for DR of observables computed in the LLL.
This was first reported for the density of states in the LLL in \cite{Wegner83,BREZIN198424}, and further explored in \cite{Tigran1,Tigran2,Tigran3}. However, the underlying connection to the PS SUSY theory \eqref{PS-exact} was not made visible. 
The flowchart below shows the similarity to the mechanism for RF models at criticality. In this paper we describe the SUSY and DR features for a system of bosonic charged particles. 
\begin{align}
\boxed{\text{dis. electr. gas}}\xrightarrow{\text{LLL}} &\boxed{ \text{chiral SUSY}}\xrightarrow{\text{DR}} \boxed{d-2\text{ theory}} \nonumber\\
&\hspace{1cm}\big\uparrow \, \mbox{\small susy LLL} \nonumber\\ & \boxed{\text{magnetic PS}} \nonumber
\end{align}
\textbf{Disordered electron gas:} Consider a scalar field theory in a Euclidean $d$-dimensional space that is coupled to a two-dimensional external gauge field, in the presence of a disorder interaction. It is described by the action:
\be\label{Eucl-action}
S[\phi,H]=\int d^dx \big[ (D_j\phi)^\dagger D_j\phi + (\partial_\mu\phi)^2 + H(x)\phi^\dagger\phi\big]\,.
\ee
Here $D_j=\partial_j-i A_j$ are covariant derivatives with the indices taking values $i, j=1,2$, and $\mu=3,\cdots, d$. The third term in~\eqref{Eucl-action} is chosen to have the form $H(x)=-B+h(x)$, consisting of a large, constant magnetic field $B$ and $h(x)$ a disorder drawn from a distribution $\mathcal{P}(h)$ with the following property: \vspace{-0.1cm}
\begin{align}\label{dis-avg}
\overline{\exp(-{h(x)\sigma(x)})}&=\int \mathcal{D}h\, \mathcal{P}(h)\exp(-{h(x)\sigma(x)}) \nonumber \\  &=\exp(-m^2\sigma(x)-\lambda \, \sigma(x)^2)\,.
\end{align}
The constants $m^2$ and $\lambda$ characterize the disorder. 
This is the most simple form - a more general polynomial of $\sigma$ in the definition of $\mathcal{P}$ is also allowed. We consider a quenched disorder and focus only on the 
disorder averaged correlation functions $\langle A(\phi)\rangle $ that are computed from the path integral as follows: \vspace{-0.1cm}
\be\label{dis-observables}
\overline{\langle A(\phi)\rangle} = \int \mathcal{D}h\, \mathcal{P}(h)\Big(\frac{1}{Z}\int \mathcal{D}\phi \, A(\phi)\, e^{-S[\phi,h]}\Big)\,.
\ee
where $Z=\int \mathcal{D}\phi \, \exp [-S[\phi,H]]$. Since the action is quadratic for any given configuration of $h(x)$ it is possible to carry out the path integral exactly to write $Z=\text{det}^{-1}(-D_j^2-\partial_\mu^2+H)$. The inverse of $Z$ can be obtained as a path integral of scalar fermions $\psi^\dagger,\psi$ with the quadratic Lagrangian $\psi^\dagger (-D_j^2-\partial_\mu^2+H(x))\psi$ \cite{Efetov:1983xg}.  Denoting the fermionic action as $S[\psi,H]$, one can write: 
\be\label{avgAtheory}
\overline{\langle A(\phi)\rangle} =\! \int \!\mathcal{D}h \mathcal{P}(h)\!\!\int\!\mathcal{D}\phi\mathcal{D}\psi \, A(\phi)\, e^{-S[\phi,H]-S[\psi,H]}\,.
\ee
Now we can carry out the disorder average, since all the $h$ dependence is in the exponential. Using  \eqref{dis-avg} gives us an effective theory for disorder-averaged correlation funcitons $\overline{\langle A(\phi)\rangle} = \int \mathcal{D}\phi\mathcal{D}\psi \, A(\phi)\, \exp[-S[\phi,\psi]]$, where the action $S[\phi,\psi]]$ couples $\phi$ and $\psi$ in the following way:
\begin{align}\label{bos-fer}
S[\phi,\psi]=\int & d^dx \big( |D_j\phi|^2 + |\partial_\mu\phi|^2+|D_j\psi|^2 + |\partial_\mu\psi|^2\nonumber\\ & -B\,(|\phi|^2+|\psi|^2)+ V(|\phi|^2+|\psi|^2) \big)\,.
\end{align}
For our disorder distribution $V(\sigma)=m^2\sigma+\lambda \,\sigma^2$\,. \vspace{-0.1cm} 

We would now like to understand the large magnetic field limit of the theory \eqref{bos-fer}, following \cite{Geracie:2014nka}.  
Let us identify the constant $B$ with the external magnetic field by setting $\varepsilon^{ij} \partial_i A_j= B$ where $\varepsilon^{ij}$ is the antisymmetric tensor and $\varepsilon^{12} = - \varepsilon_{12}=1$. This allows us to combine the covariant derivatives and $B$, i.e. the terms $|D_j\phi|^2+B|\phi|^2+(\phi\to \psi)$ in \eqref{bos-fer} as follows: \vspace{-0.1cm}
\begin{align}\label{bos-fer-2}
\frac{\eta^{ij}+i\varepsilon^{ij}}{4}((D_i\phi)^\dagger D_j\phi +(D_i\psi)^\dagger D_j\psi) \,.
\end{align}
The tensor  $\frac 12({\eta^{ij}+i\varepsilon^{ij}}) =  2e^i\bar{e}^j$ is a projector on the eigenvector $e_i = \frac{1}{2} (\delta_{i}^{1} - i \delta_{i}^{2})$, with $\bar{e}_i = \frac{1}{2}(\delta_{i}^{1} + i \delta_{i}^{2})$ being its conjugate. Then \eqref{bos-fer-2} can be compactly written as  
$$(\bar{e}^iD_i \phi)^{\dagger} (\bar{e}^jD_j \phi)+(\bar{e}^iD_i \psi)^{\dagger} (\bar{e}^jD_j \psi).$$
For large magnetic field we introduce a dimensionless parameter $\alpha:=B\,m^{-2}\gg 1 $ \footnote{Here any other dimensionful parameter can be used instead of $m$, e.g. $\lambda$ if $d\neq 4$. We are also assuming $\lambda\, m^{d-4}$ is fixed.}. Let us also choose the symmetric gauge: $A_i=\frac{B}{2}\varepsilon_{ij}x^j$ which makes the covariant derivatives: $D_i=\partial_i-i\frac B2\varepsilon_{ij}x^j$. To see the effect of large $B$ we may rescale the coordinates $x^1, x^2$ as  $x^j= \alpha^{-\frac 12}\,\hat{x}^j$, and the derivatives $\partial_j=\alpha^{\frac 12}\,\hat{\partial}_j$. Then one has the hatted covariant derivatives:
\be\label{hat-cov}
D_i=\sqrt \alpha(\hat{\partial}_i-\frac i2 m^2\varepsilon_{ij}\hat{x}^j)=\sqrt \alpha\, \widehat{D}_i\,.
\ee
This essentially puts a $\sqrt \alpha$ in front of  \eqref{bos-fer-2}.  We use a Hubbard-Stratonovich transformation to take $\alpha \gg 1$: 
\begin{align}\label{eq:aux-fields}
&\exp\!\big[\!- \alpha\mbox{$\int$}  |\bar{e}^i\widehat{D}_i \phi|^2  +|\bar{e}^i\widehat{D}_i\psi|^2\big] = \mbox{$\int \mathcal{D}^2 \chi \exp\big[ \! - \!
\int$}\chi_1^{\dagger}\bar{e}^i\widehat{D}_i \phi \nonumber\\ & \hspace{2cm}+ \chi_2^{\dagger}\bar{e}^i\widehat{D}_i \psi  +\text{c.c.}- \frac{|\chi_1|^2+|\chi_2|^2}{ \alpha}\big].
\end{align}
Here $\mathcal{D}^2 \chi:=\mathcal{D} \chi_1\mathcal{D}\chi_2$ denotes the introduction of a bosonic and fermionic auxilliary field $\chi_1$ and $\chi_2$ respectively in the path integral. The action in \eqref{bos-fer} may then be replaced by the following: \vspace{-0.2cm}
\begin{align}\label{bos-fer-chi}
&S[\phi,\psi,\chi_1,\chi_2]=\int  d^dx \big[\chi_1^{\dagger}\bar{e}^i\widehat{D}_i \phi+ \chi_2^{\dagger}\bar{e}^i\widehat{D}_i \psi+\text{c.c.} \nonumber\\ & \hspace{-0.3cm}\!\!-  \frac{|\chi_1|^2+|\chi_2|^2}{\alpha} +|\partial_\mu\phi|^2+|\partial_\mu\psi|^2+ V(|\phi|^2\! +\! |\psi|^2) \big]\,.
\end{align} 
For very large $B$ (i.e. large $\alpha$) the terms quadratic in $\chi_{1,2}$ vanish. The $\chi_{1,2}$-s become Lagrange multiplier fields that impose the conditions 
\be\label{LLLcond-1}
\bar{e}^i\widehat{D}_i \phi=\bar{e}^i\widehat{D}_i \psi=0\,.
\ee
Here $\bar{e}^i \widehat{D}_i=\partial_{\hat{\bar{z}}}+\frac{m^2}{4}\hat{z}$ 
in complex coordinates $z:=x+iy$.
In the non-hatted coordinates the solutions are given by $\phi=e^{-\frac{B}{4}|z|^2}u(z,x^\mu)$, $\psi=e^{-\frac{B}{4}|z|^2}v(z,x^\mu)$,  where $u \, (v)$ is a bosonic (fermionic) field, holomorphic in $z$.
These are the lowest Landau level (LLL) conditions on $\phi$ and $\psi$, corresponding to the fact that in a strong magnetic field the particles will be in the ground state. \\ \\
\textbf{Magnetic Parisi-Sourlas theory:}
To show how \eqref{bos-fer-chi} is related to a Parisi-Sourlas (PS) theory, we introduce a `magnetic Parisi-Sourlas' theory, which has a deformed OSp$(d|2)$ SUSY. Its superfield action is:
\begin{align}\label{eq:susy-gen}
S[\Phi]=\int \text{d}^{d|2}y\, \Big[& -((g^{(2|2)})^{ab}+i(\varepsilon^{(2|2)})^{ab}) (\widetilde{D}_a \Phi^\dagger) (D_b \Phi)\nonumber\\
&+|\partial_\mu\Phi|^2+ V(\Phi^\dagger\Phi) \Big]\,,
\end{align}
Let us introduce some new notation: we denote superspace coordinates as $y^A=(y^a,y^\mu)$ such that $y^{a}=(x^1,x^2,\theta_1,\theta_2)$ and $y^{\mu}=x^\mu$.  The $\theta_1,\theta_2$ are Grassmann coordinates. We will use indices $p,q$ to denote them i.e.  $y^p=(\theta_1,\theta_2)$, while $i,j$ denote $y^i=(x^1,x^2)$.

It is more convenient to use complex Grassmann coordinates $\theta=\theta_1-i\theta_2$, $\thetab=\theta_1+i\theta_2$ obeying $\theta^{*} = \thetab$, $\thetab^{*}=\theta$, and the Grassmann integral $\int \text{d}\theta \, \text{d}\thetab \, \thetab \theta=1$\,. 
We have also introduced the superfield $\Phi(y)=\Phi_0(x)+\theta \Phi_{\theta}(x)+\thetab \Phi_{\thetab}(x)+ \theta\thetab \Phi_{\theta\thetab}(x)$, and analogously its conjugate $\Phi^\dagger(y)$. The super-covariant derivatives are defined as $D_a=\partial_a-iA_{a}(x,\theta), \widetilde{D}_a = \partial_a + i A_a$, where we have a rank-1 background `SUSY gauge' field $(A_a(y),0)$. Finally we have the $4\times 4$ tensors:
\be\label{tensors}
g^{(2|2) ab}:=\left(\begin{array}{cc}
 \eta & \ 0 \\
 0 & \ i\,\varepsilon  \end{array}\right)\,, \ \varepsilon^{(2|2) ab} :=\left(\begin{array}{cc}
\varepsilon & \ 0 \\
 0 & \ i\, \eta  \end{array}\right)\,
\ee
where $\eta$ and $\epsilon$ are the same $2\times 2$ tensors appearing in \eqref{bos-fer-2}. \\ \\
The theory has a gauge symmetry under:
\be
A_a\to A_a+\partial_a \Lambda(y)\,,  \ \Phi\to e^{i\Lambda(y)}\Phi\,.
\ee
where $\Lambda$ is an OSp superscalar. Notice that the presence of $A^a$ breaks the OSp$(d|2)$ symmetry in \eqref{eq:susy-gen}, i.e. if we set $A^a=0$ then the theory \eqref{eq:susy-gen} reduces to an exact Parisi-Sourlas theory like \eqref{PS-exact}.  See Supplemental Materials (SM) for more details on the broken symmetries. 

From the forms of $g^{(2|2)}$ and $\varepsilon^{(2|2)}$ it is straightforward to see that $S[\Phi]$ can be brought to the form
\begin{align}\label{Sup-action-2}
&S[\Phi]=\int \text{d}^{d|2}y\, \Big[- (\eta^{ij}+ i\varepsilon^{ij})(\widetilde{D}_i \Phi^{\dagger}) D_j \Phi \nonumber\\
&+ (\eta^{pq}-i\varepsilon^{pq})(\widetilde{D}_p \Phi^{\dagger}) D_q \Phi+(\partial_\mu \Phi)^2+ V(\Phi^\dagger\Phi) \Big]\,.
\end{align}
The combinations of $\eta$ and $\varepsilon$ let us use the projector shown below \eqref{bos-fer-2}. One simply has to introduce an extra pair of vectors $e^p = \frac{1}{2} (\delta^{3 p} + i \delta^{4 p})\:, \bar{e}^p = \frac{1}{2} (\delta^{3 p} - i \delta^{4 p})$.

Let us now fix the SUSY gauge field to be: $A^a=-\{\frac{B}2x^2,-\frac B2 x^1, \frac{iB'}2 \theta_1,\frac{iB'}2 \theta_2\}$\,. The $B$ and $B'$ are free parameters, analogous to two independent magnetic field components. For later use, we define $\widetilde{B}=B+B'=\varepsilon^{(2|2)ab}\partial_aA_b$. To see the effect of large $B,B'$ we may define the dimensionless parameters $\alpha=B\,m^{-2}\gg 1,  \alpha'=B'm^{-2}\gg 1$. If we rescale $x^j=\hat{x}^j/\sqrt{\alpha}$ and $\theta_p=\hat{\theta}^p/\sqrt{\alpha'}$, we obtain, analogous to \eqref{hat-cov}, the hatted bosonic and fermionic covariant derivatives:
\begin{align}\label{Phi-X1X2}
    D_i&=\sqrt{\alpha}(\hat{\partial}_i-\frac i2 m^2\varepsilon_{ij}\hat{x}^j)=\sqrt{\alpha}\, \widehat{D}_i\,.\\
    D_p&=\sqrt{\alpha'}(\hat{\partial}_p-\frac 12  m^2\eta_{pq}\hat{\theta}^q)=\sqrt{\alpha'}\, \widehat{D}_p\,.
\end{align}
We repeat the steps that led us from \eqref{bos-fer} to \eqref{eq:aux-fields}. This time we introduce a pair of Hubbard-Stratonovich auxiliary superfields $X_1, X_2$ for the bosonic and fermionic covariant derivatives in \eqref{Sup-action-2} respectively. It is then possible to write \eqref{Sup-action-2} as
\begin{align}\label{Sup-action-3}
S[\Phi &,X_1,X_2]=\int \text{d}^{d|2}y\, \Big[ -X_1^\dagger(\bar{e}^i\widehat{D}_i\Phi)+ X_2^\dagger(\bar{e}^p \widehat{D}_p\Phi) +\text{c.c.}\nonumber\\
&+ \frac{X_1^\dagger X_1}{{\alpha}}- \frac{X_2^\dagger X_2}{{\alpha'}}+(\partial_\mu \Phi)^2+ V(\Phi^\dagger\Phi) \Big]\,.
\end{align}
The conditions $\alpha\to \infty$ and $\alpha'\to \infty$ (i.e. large $B$ and $B'$) remove the $|X_1|^2$ and $|X_2|^2$ terms respectively. The $X_1^\dagger, X_2^\dagger$ terms become Lagrange multipliers, implying the following conditions on $\Phi$: 
\begin{align}
\label{Btoinf} B\to \, &\infty : \quad \bar{e}^i\widehat{D}_i \, \Phi =0\\
\label{B'toinf} B'\to \, &\infty : \quad \bar{e}^p \widehat{D}_p \, \Phi=0\,.
\end{align}
Here $\bar{e}^p \widehat{D}_p=\partial_{\hat{\bar{\theta}}} - \frac{m^2}{4}\hat{\theta}$ or $\bar{e}^p D_p=\partial_{\bar{\theta}} - \frac{B'}{4}\theta$  (and $\bar{e}^i\widehat{D}_i$ and $\bar{e}^iD_i$ as defined before). We will call \eqref{Btoinf} and \eqref{B'toinf} the bosonic and fermionic LLL condition respectively and refer to them together as the SUSY-LLL conditions. 

Imposing \eqref{B'toinf} sets $\Phi_{\thetab} = 0$ and $\Phi_{\theta\thetab} = -\frac{B'}{4} \Phi_0$. If we identify $\Phi_0=\phi$, $\Phi_\theta=\sqrt{B/2}\,\psi$ and carry out the $\theta,\thetab$ integrals in \eqref{Sup-action-3} the theory reduces to \eqref{bos-fer-chi} i.e. the disorder-averaged theory for finite $B$. If we further impose $B\to \infty$ i.e. \eqref{Btoinf} we get the LLL limit of the same. To summarize: \emph{the disorder averaged theory is recovered as a special limit of the magnetic PS theory}! \\

The auxiliary fields $X_1$, $X_2$ can be expressed in terms of $\Phi$ using the EOMs and SUSY-LLL conditions. This will be important in the context of DR of correlation functions, as we will show in the next section. 
We will follow a procedure that uses an LLL projection (see e.g. \cite{Nguyen:2014uea}). 
If we vary \eqref{Sup-action-3} with respect to $\Phid$ we get \footnote{Below we keep $\alpha$ factors explicit in order to switch between hatted and non-hatted coordinates easily.}:
\be\label{eomPhi}
\partial^2\Phi= \alpha^{-\frac 12}\bar{\text{D}}_{k} X_k+\delta_{\Phid}V(\Phi)\,.
\ee
Here we have introduced the following two component vectors for convenience: $\text{D}:=(\bar{e}^iD_i \,,  -\bar{e}^pD_p)$\, and $\bar{\text{D}}:=(e^iD_i \,,  -e^pD_p)$. The $k=1,2$ indices indicate their components, e.g. $\text{D}_1=\bar{e}^iD_i, \bar{\text{D}}_1=e^iD_i$, etc. Repeated $k$ indices always imply summation.

We will use \eqref{eomPhi} to write $X_k$ in terms of $\Phi$ and $V$. For this we define the following projection operators:
\begin{align}
     P_z := \sum_{n=0}^{\infty}\frac{1}{n!(B/2)^n} \bar{\text{D}}_{1}^n {\text{D}}_{1}^n\,, \ \ 
    P_{\theta}:=1+\frac{2}{B'} \bar{\text{D}}_{2}{\text{D}}_{2}\,. \label{eq:proj}
\end{align}
For simplicity we will set $B=B'$ below.
The projectors $P_z$ and $P_\theta$ project any function to the bosonic and fermionic  LLL limits respectively (to see this, it is important to use $[{\text{D}},\bar{\text{D}}\}= - B/2$ \footnote{Here we use a graded commutator which is a commutator  if $A$ or $B$ is bosonic, and an anticommutator if both are fermionic.}). We combine them to get a SUSY-LLL projector $P_{\text{susy}}:=P_zP_\theta$. This means for any function $F(y)$, the SUSY-LLL projection  will satisfy $\text{D}_k P_{\text{susy}}F=0$. This also implies the substitution $\text{D}_k F=\text{D}_k\,(1-P_{\text{susy}})F$ that we will use below \footnote{It can be easily checked that \eqref{eq:proj} satisfy the projector properties $P^2_{i} F(y) = P_{i} F(y)$, and project any function onto the LLL level such that $D_{\zb} P_{z} F(y) = D_{\thetab} P_{\theta} F(y) = 0$ \:. }\,.

Notice that we can eliminate the l.h.s. of \eqref{eomPhi} by acting with $\text{D}$. This lets us write $\alpha^{-\frac 12}\text{D}_k\bar{\text{D}}_{k'}X_{k'}+\text{D}_k\delta_{\Phid}V=0$. We may now use the substitution using $P_{\text{susy}}$  pointed out above for $F=\delta_{\Phid}V$, and write: 
\be\label{Xeqn}
\frac{\text{D}_k\bar{\text{D}}_{k'}X_k'}{\sqrt \alpha} = \text{D}_k\bigg[\frac{\bar{\text{D}}_{k_1}\text{D}_{k_1}}{(B/2)} + \frac{\bar{\text{D}}_{k_1}\bar{\text{D}}_{k_2}\text{D}_{k_1}\text{D}_{k_2}}{2 (B/2)^2}+\cdots\bigg]\delta_{\Phid}V\,.
\ee
The terms in parentheses is the $P_{\text{susy}}-1$ operator (repeated indices summed). It is then easy to see that \eqref{Xeqn} is solved by 
\be
X_{k}=\sum_{n=1}^{\infty}\frac{\sqrt{\alpha}}{n!(B/2)^n} \prod_{i=1}^{n-1}\bar{\text{D}}_{k_i}\, \prod_{j=1}^{n-1}{\text{D}}_{k_j}{\text{D}}_{k}\, \delta_{\Phid} V(\Phi)\,. \label{eq:Xexp}
\ee
Correlation functions of composite operators involving $X_1, X_2$ can then be written in terms of correlators of $\Phi$. {This requires resumming \eqref{eq:Xexp}, which we do in the SM.}
\\ \\
\textbf{Dimensional reduction:} We will now show DR of a sector of the magnetic PS theory in SUSY-LLL limit. For demonstration purposes we will assume the  potential  $V(\Phi)=\lambda |\Phi|^4$. 
Written compactly, the solution of the SUSY-LLL conditions is:
\begin{equation}\label{slllsol}
    \Phi(y)= e^{-\frac{B}{4}|y^a|^2}U(\theta,z,x^\mu) \,,
\end{equation}
Here $U(z,x)=u(z,x)+\sqrt{\frac{B}{2}}\, \theta\, v(z,x)$, and $|y^a|^2=|z|^2+\theta\thetab$. Also $u$ and $v$ are the holomorphic fields associated respectively to $\phi$ and $\psi$ introduced below \eqref{LLLcond-1}.
If we use the above form of $\Phi$ in the action \eqref{Sup-action-3} we get 
\begin{align}\label{eq:susylll}
S=\int \text{d}y&  \Big[e^{-\frac{B}{2}|y^a|^2} |\partial_\mu U|^2 + \lambda\, \big(e^{-\frac{B}{2}|y^a|^2} |U|^2\big)^2\Big]\,.
\end{align}
In \cite{BREZIN198424} the above form was observed by directly using LLL conditions in \eqref{bos-fer}.
With \eqref{eq:susylll} we can compute correlation functions of $\Phi$ from those of $U$. The simplest is the two point function  given by 
\begin{equation}
\hspace{-0.2cm}\langle\Phid(y_1)\Phi(y_2)\rangle \! =\! f(x_{12}^\mu)\,e^{\frac{B}{2}(z_2\zb_1+\theta_2\thetab_1)-\frac B4 (|y_1^a|^2+|y_2^a|^2)}\label{PhiPhi-gen}\,.
\end{equation}
The explicit $\bar{z}_1$, $z_2$ dependence follows from modified supertranslation symmetry of \eqref{eq:susylll} under $(z,\theta)\to (z+\epsilon_z,\theta+\epsilon_\theta)$ and $U\to (1-\epsilon_z\partial_z-\epsilon_\theta\partial_\theta-\frac B2 (z\bar\epsilon_z+\theta\bar{\epsilon}_\theta))U $. The function $f$ is given by
\begin{align}
&f(x_{12}^\mu)=\frac{1}{Z}\int \mathcal{D}\phi\, \phi^{\dagger}(x_1)\phi(x_2)\, e^{-S_{d-2}[\phi]}\,,\label{Grossetalresult}\\
&S_{d-2}[\phi]:=\int \text{d}^{d-2}x \Big[|\partial_\mu\phi|^2+V(\phi) \Big]\,,\label{action-dimred}
\end{align}
with $Z$ the partition function of a $d-2$ dimensional action $S_{d-2}[\phi]$.  This specific result was derived in \cite{BREZIN198424} explicitly from the action of $U$ using Feynman diagrams. 

There is a simple way to see this DR and  generalize it to more observables
from the action of $\Phi$ \eqref{Sup-action-3}. One can split the theory as: $S[\Phi,X_1, X_2]=S_{\text{PS}} + S_{(1)}$, and for $\alpha,\alpha'\to \infty$ each part is given by  

\begin{align}
&S_{\text{PS}}:=\int \text{d}y \Big[|\partial_\mu\Phi|^2+V(\Phi) \Big]\label{action-PS}\,,\\
&S_{(1)}:=  \int \text{d}y\Big[ X_2^\dagger(\bar{e}^pD_p\Phi)-X_1^\dagger(\bar{e}^iD_i\Phi) +\text{c.c.} \label{S-extra}\Big]\,.
\end{align}
The $S_{\text{PS}}$ looks like a pure PS theory (compare with \eqref{PS-exact}), and in fact has a trivial OSp$(2|2)$ symmetry in the coordinates $z,\zb,\theta,\thetab$. 
By diagonalizing the quadratic terms we see that the $\Phid$-$\Phi$ propagator gets no contribution from $S_{(1)}$. 
One can now compute a general correlation function $A(\{\Phi(y)\}):=\langle \Phi(y_1)\cdots \Phi(y_n)\Phid(y'_1)\cdots \Phid(y'_m)\rangle$ in perturbation theory. The $X$ fields play no role, as the interaction $V$ is entirely made of $\Phi$'s. If we restrict the external points $y_i$ and $y'_j$ on the hyperplane $\mathcal{M}_{d-2}: y^a=0$ then every Feynman diagram will respect the PS dimensional reduction \footnote{See App. C of \cite{Kaviraj:2019tbg}.}. This establishes the property
\begin{equation}\label{dim-red-gen}
   A(\{\Phi(y\in \mathcal{M}_{d-2})\})= A(\{\phi(x)\})_{S_{d-2}} \,.
\end{equation}
Here the r.h.s. is computed using \eqref{action-dimred}. Notice that correlation functions restricted spatially define a defect. In \eqref{dim-red-gen} the defect theory is special as it is local when $S_{d-2}$ is local. We elaborate on this in the SM. 

From \eqref{dim-red-gen} one can obtain the full two-point function \eqref{PhiPhi-gen} if \eqref{slllsol} is imposed on external fields along with the modified supertranslation (see below \eqref{PhiPhi-gen}). 
To compute a general $A(\Phi)$ with external points  $y^a\notin\mathcal{M}_{d-2}$, we may use the action \eqref{eq:susylll} so that in any Feynman diagram the $y^a$ coordinates  enter only exponentially in the interaction and the free propagator.  
So, for every order of $\lambda$, the vertex integral over $y^a$ can be carried out easily. 
To demonstrate this consider the two-point function of the composite  $\mathcal{O}=2^{-\frac 12}\Phid\Phi$ in $d=2$:
\be\label{Phi2-2ptfn}
\langle\mathcal{O}(y_1)\mathcal{O}(y_2)\rangle=\sigma+\tilde{\lambda}\, \sigma^{\frac 12}+4\,\tilde{\lambda}^2(\sigma^{\frac 23}+\sigma^{\frac 12}+\mbox{$\frac 12$}\sigma^{\frac 13}+\sigma)\,.
\ee
Here $\tilde{\lambda}=2\pi\lambda$ and we denote $\sigma=\exp (-\frac{B}{2}(|z_{12}^2|+\theta_{12}\thetab_{12}))$. {In \eqref{Phi2-2ptfn} each term $\sigma^\delta$ corresponds to distinct Feynman integrals. In $d>2$\,, each integral will have an additional $x^\mu$ dependence wich modifies $\sigma^\delta\to \sigma^\delta I_\delta(x^{\mu})$.
}\\ \\ 
\textbf{Non-relativistic setup:}  
An important application of our setup lies in the quantum Hall effect (QHE). In QHE charged particles in a magnetic field with some interaction are often modeled as a nonrelativistic field theory. A proper model should contain interactions between electrons, here we instead work with a toy model of noninteracting bosons in $2+1$ dimensions: 
\be\label{NR-action}
S[\phi,h]=\int dt \, d^2x \big[ \phi^\dagger\partial_t \phi-\frac{|D_j\phi|^2}{2m}  + h(x,t)\phi^\dagger\phi\big]\,.
\ee
The spatial directions ($x^j=x^1,x^2$) are coupled to a magnetic field as before. The $\phi$ is taken to be a bosonic field \footnote{Although our discussions below can be straightforwadly generalized for fermions.}. 
To connect to the SUSY theory we take the interaction $h(x,t)=\frac{\widetilde{B}}{2m}+V(x,t)$. Here $V(x,t)$ is a disorder that fluctuates over both space and time, and satisfies $\overline{V(x,t)}=0, \overline{V(x_1,t_1)V(x_2,t_2)}=\lambda \, \delta(\vec{x}_1-\vec{x}_2)\delta(t_1-t_2)$. 

Let us focus on only the disorder averaged overvables $\overline{A(\phi)}$. Then the analysis is identical to the one we had from \eqref{bos-fer} to \eqref{Sup-action-3}, with the kinetic term in $\partial_\mu$ in the previous ones being replaced by the one with $\partial_t$. Therefore we introduce a nonrelativistic magnetic PS action \vspace{-0.1cm}
\begin{align}\label{eq:susy-gen-met}
S[\Phi]=\int \text{d}t\,\text{d}y\,\sqrt{|g|} \Big[ & - \frac{g^{ab}}{2m}(\widetilde{D}_a \Phi^{\dagger})(D_b \Phi)+\frac{\widetilde{B}}{2m}|\Phi|^2\nonumber\\
& +i \Phi^{\dagger} D_t \Phi +V(\Phi) \Big]\,.
\end{align}
Recalling that $\widetilde{B}=\varepsilon^{(2|2)ab}\partial_aA_b$, the top line of \eqref{eq:susy-gen-met} is identical to that of \eqref{eq:susy-gen} up to total derivatives. Below we assume $B=B'$. We have added a temporal component to the super gauge field $A^a$, so that $D_t=\partial_t-iA_t$. When $A_t=0$ we can map \eqref{NR-action} to \eqref{eq:susy-gen-met}. {Although other SUSY models of the QHE exist \cite{Hasebe:2007gt, Hasebe:2009he}  they are not directly connected to \eqref{PS-exact} or a disorder theory}. 

In \eqref{eq:susy-gen-met} we identify two symmetries: 1. gauge: $\delta A_0=\partial_0 \alpha$, $\delta A_a=\partial_a \alpha$,  $\delta \Phi=i\alpha\Phi$, and 2. diffeomorphism:  $y^{a}\to y^{a}+\epsilon^{a}(y)$ { (see SM for details)}. The conserved currents associated to these are defined by the variation of the action:
\be\label{var-ac}
\delta S=\int \text{d}t\,\text{d}y\,\big(\frac{1}{2} T^{ab}\delta g_{ab}+\rho \delta A_{0} +J^{a}\delta A_{a}\big)\,.
\ee
We call $\rho$, $J^a$ and $T^{ab}$ the super-charge density, super-current and super-stress tensor respectively.  
They satisfy super-Ward identities, derived in \cite{Kaviraj:2024cwf}:
\begin{align}
\partial_0\rho+\partial^{a}J_{a}&=0\:, \quad \partial^{c}{T^{a}}_cg_{ab} + B J^{a}\varepsilon_{ba}=0 \label{cons1}\,.
\end{align}
The first one follows from gauge symmetry. The second follows from relating the deformations $\delta g$ and $\delta A$ to the diffeomorphism transformation $\epsilon^a(y)$  \footnote{One has to use $\delta\Phi=\epsilon^{a}\partial_{a}\Phi$ , $\delta A_{a}=\epsilon^{b}\partial_{b}A_{a}+\partial_{a}\epsilon^{b}A_{b}$ and $\delta g_{ab}=\epsilon^{c}\partial_{c}g_{ab}+\partial_{b}\epsilon^{c}g_{ac}+\sigma_{(a,b)}\partial_{a}\epsilon^{c}g_{bc}$\,.
Here $\sigma_{(a,b)}=-1$ when both $a,b$ are fermionic indices, and 1 otherwise.}.

The super-current is found by varying the action~\eqref{eq:susy-gen-met} with respect to the gauge fields $A_a = \{A_i, A_{p}\}$:
\be\label{susy-j}
i J^{i} =  e^i \Phi^{\dagger} X_1 - \bar{e}^i X_{1}^{\dagger} \Phi\, , \   iJ^{p} = \bar{e}^p X_{2}^{\dagger} \Phi - e^p \Phi^{\dagger} X_2 \:.
\ee
Similarly, varying the component $A_0$ we get $\rho = \Phi^{\dagger} \Phi$. Finally, the super-stress-tensor is derived from varying~\eqref{eq:susy-gen-met} with respect to the metric, leading to: 
\begin{align}\label{susy-T}
        T_{ij} &= -2 \bar{e}_j X^{\dagger}_1 D_i \Phi - 2 e_j (\widetilde{D}_i \Phi^{\dagger}) X_1 - g_{ij} \Big[2 - \vec\Phi\cdot \vec\delta_{\Phi}\Big]V \:, \nonumber\\
    T_{pq} &= 2 \bar{e}_q X^{\dagger}_2 D_p \Phi +2 e_q (\widetilde{D}_p \Phi^{\dagger}) X_2 - g_{pq} \Big[2 -  \vec\Phi\cdot \vec\delta_{\Phi} \Big]V\:, \nonumber \\
    T_{ip}&=\frac{1}{m}(\widetilde{D}_{(i}\Phi^{\dagger}) D_{p)}\Phi\:. 
\end{align}
Here $\vec\Phi\cdot\vec\delta_\Phi:= \Phi^{\dagger} \delta_{\Phi^\dagger} + \Phi \delta_{\Phi}$. We can replace $X_i, X^{\dagger}_i$ by $\Phi, \Phi^{\dagger}$ using~\eqref{eq:Xexp}, and check \eqref{cons1} at the classical level. 

Correlation functions of $J$ and $T$ are computed in the LLL using the action \eqref{eq:susylll} and the replacement \eqref{eq:Xexp}. One-point functions vanish, and higher-point functions have a schematic expansion of the form 

\be
\langle J ...\rangle\sim \sum_{n,m}\bar{\text{D}}^n \text{D}^m\langle \Phid(y'_1) ... \Phid(y'_i)\Phi(y_1) ...\Phi(y_i)\rangle\,. 
\ee
The $4n$-point function in the r.h.s. can be computed perturbatively, of which we show an example in the SM. 

Correlation functions of $J$ and $T$ are related to transport properties, e.g. the two-point function of $J_i$ and $J_j$ defines the conductivity tensor $\sigma_{ij}$. Generalizing this we can define a SUSY conductivity tensor  $ \langle J_a(y)J_b(0)\rangle= \partial_0\sigma_{ab}(y). $
 Since $\Phi$, $\Phi^\dagger$ are related to disorder averaged observables, $J$ and $T$ are as well. Hence $\sigma_{ab}$ is well defined in the disorder theory. The Ward identities relate its fermionic components to the bosonic ones, i.e. the non-SUSY conductivity, $
    \langle J^{\theta} (y) J^{\thetab} (0) \rangle = - \langle J^{z} (y) J^{\zb} (0) \rangle + O(z,\zb)\,,$
see the SM. \\

\textbf{Outlook:}
We presented a magnetic Parisi-Sourlas theory that acts as an effective theory of charged particles in a magnetic field and a disorder potential. Its connection to usual PS SUSY results in dimensional reduction in a class of correlation functions, and implies the presence of conserved super-currents and SUSY Ward identities in disorder averaged observables.

The existence of a magnetic PS model raises a number of questions. As a SUSY quantum mechanical model, its energy spectrum (super Landau levels) deserves a more formal investigation. Particularly interesting is the SUSY structure and DR of the ground states (analogues of Laughlin wavefunctions) which are ordinarily related to correlators of a 2d CFT \cite{Moore:1991ks, tong2016lecturesquantumhalleffect}.
It would be worthwhile to explore the model using localization arguments like \cite{LeFloch:2025qjc}. Also, the presence of magnetic interaction connects our setup to stochastic systems with nonreciprocal forces for which an $N=1$ SUSY was demonstrated in \cite{sethi2026} - this  warrants a careful exploration. Our disorder problem is a special case of the toy models used in studying fractional QHE - where  such models are coupled to a Chern-Simons (CS) term encoding the filling fraction one is interested in \cite{PhysRevLett.62.82}. It would be interesting to understand the SUSY extension of the CS theory. { See \cite{Hasebe:2006jf, Hasebe:2007au} for works related to some of these questions}.

Finally, we note the possibility of testing our SUSY predictions — DR and the new Ward identities — experimentally. Our model could in principle be realized by a cyclotron with a carefully tuned random electric potential, where SUSY observables would correspond to disorder-averaged correlation functions. In particular, it would be interesting to identify new transport coefficients linked to supercurrent correlations.\\ \\
\textbf{Acknowledgement:} We thank Ant\'onio Antunes, \'Edouard Br\'ezin, Gautam Mandal, Miguel Paulos, Slava Rychkov and participants of DWDS26 workshop for useful discussions. 
PvV is funded by the European Union under grant ERC–AdG–101198870, IGTaFT, and under ERC, FUNBOOTS project no. 101043588). 

%

\clearpage
\onecolumngrid

\begin{center}
{\large\bfseries Supplemental Material}
\end{center}
\vspace{0.5cm}

\setcounter{section}{0}
\setcounter{equation}{0}
\setcounter{figure}{0}
\setcounter{table}{0}
\renewcommand{\thesection}{S\arabic{section}}
\renewcommand{\theequation}{S\arabic{equation}}
\renewcommand{\thefigure}{S\arabic{figure}}
\renewcommand{\thetable}{S\arabic{table}}
\def\theHsection{S\arabic{section}}
\def\theHequation{S\arabic{equation}}
\def\theHfigure{S\arabic{figure}}
\def\theHtable{S\arabic{table}}

\section{Symmetries and other properties of magnetic Parisi-Sourlas theory}\label{sec:SM-sym}

In this section we discuss some general aspects of the magnetic Parisi-Sourlas (PS) model that we defined in eq. (12) of the main text, in more detail. For convenience we repeat the form of the action:
\begin{equation}\label{magneticPS}
    S[\Phi]=\int \text{d}^{d|2}y\, \Big[ - ((g^{(2|2)})^{ab}+i(\varepsilon^{(2|2)})^{ab}) (\widetilde{D}_a \Phi^\dagger) (D_b \Phi)+|\partial_\mu\Phi|^2+ V(\Phi^\dagger\Phi) \Big]\,.
\end{equation}
Here $D_a:=\partial_a-iA_a$ is the super-covariant derivative. In the absence of the SUSY gauge field $A^a$ there is a $\mathbb{R}^{d|2}\rtimes$OSp$(d|2)$ SUSY which corresponds to translations  and rotations in superspace that leaves the distance $y^2=x_1^2+\cdots +x_d^2+2i\theta_1\theta_2$ invariant.

\medskip\noindent\textbf{Symmetries:} Let us comment on the symmetries of the action when $A^a\neq 0$. In eq. (14) of the main text we showed gauge invariance of the model.  Of course superrotations and supertranslations are no longer symmetries of the theory. 
But, as discussed above eq. (36) of the main text, the magnetic PS model is symmetric under super-diffeomorphism. To show this clearly, let us first rewrite \eqref{magneticPS} as
\begin{equation}\label{magneticPS-2}
     S[\Phi]=\int \text{d}^{d|2}y\, \Big[ - (g^{(2|2)})^{ab} (\widetilde{D}_a \Phi^\dagger) (D_b \Phi)+|\partial_\mu\Phi|^2+\widetilde{B}\,|\Phi|^2+ V(\Phi^\dagger\Phi) \Big]\,.
\end{equation}
The action in \eqref{magneticPS} is identical to that of \eqref{magneticPS-2} if we have  $\widetilde{B}=B+B'=(\varepsilon^{2|2})^{ab}\partial_aA_b$ in the former\,. This is the form we used in eq. (35) of the main text for the non-relativistic setup. It is simple to see that \eqref{magneticPS-2} is symmetric under infinitesimal local transformations $y^a\to y^a+\epsilon^a(y)$ and
\begin{align}\label{diffeomorphism}
    \delta\Phi=\epsilon^a\partial_a\Phi\,, \delta A_a=\epsilon^b\partial_b A_a+\partial_a\epsilon^b A_b\,, \delta g_{ab}=\epsilon^c\partial_c g_{ab}+\partial_b\epsilon^c g_{ac}+\sigma_{(a,b)}\partial_a\epsilon^c g_{bc}\,.
\end{align}
Recall that the indices $a,b,c$ refer to $x^1, x^2, \theta_1, \theta_2$. Here $\sigma_{(a,b)}=-1$ if both $a,b$ are fermionic and $1$ otherwise. Now, in eq. (36) the super-stress-tensor $T^{ab}$ and super-current $J^a$ are defined through the variation of the action with respect to $g^{ab}$ and $A^a$ respectively. Hence \eqref{diffeomorphism} leads to the Ward identity that relates the derivative of the stress tensor to the current (see eq. (37)).

Depending on how we gauge fix or our choice of $A^a$ there could be symmetries that were part of the SUSY transformations which remain unbroken. The case of $A^a=-\{\frac{B}2x^2,-\frac B2 x^1, \frac{iB'}2 \theta_1,\frac{iB'}2 \theta_2\}$, which is mainly considered in the paper, results in the preservation of a global (U$(1)$)$^3$ symmetry. This should be clear from our analysis below.  

\medskip\noindent\textbf{Connection to disorder:}
The magnetic PS model was introduced in the main text to describe the disordered electron gas model. While this was done in a specific limit of the parameters $B$ and $B'$, it is interesting to ask about the physical interpretation of the model in general. Specifically, the role of $B'$  that comes from the fermionic components of $A^a$ is interesting to consider.  \\ \\
To address this let us start from the action \eqref{magneticPS} and for simplicity set the interaction part $V(\Phid\Phi)=0$. In this section we will write the superfield as $\Phi(y)=\varphi(x)+\theta \psi_1(x)+\thetab \psi_2(x)+ \theta\thetab \omega(x)$ (i.e. we are setting $\Phi_0=\varphi, \Phi_{\theta}=\psi_1, \Phi_{\thetab}=\psi_2, \Phi_{\theta\thetab}=\omega$). Now if we take $A^a=-\{0,0, \frac{iB'}2 \theta_1,\frac{iB'}2 \theta_2\}$ and integrate out $\theta, \thetab$, we obtain 
\begin{equation}
S
=\int d^d x\Big[\pa\varphi^\dg\pa\omega+\pa\omega^\dg\pa\varphi+\pa\psi_1^\dg\pa\psi_1-\pa\psi^\dg_2\pa\psi_2
-4\omega^\dg\omega-\Bp(\omega^\dg\varphi+\varphi^\dg\omega)-\tfrac{\Bp^2}{4}\varphi^\dg\varphi+2\Bp\,\psi^\dg_2\psi_2\;\Big]
\label{eq:complex}
\end{equation}
As pointed out below \eqref{magneticPS}, the terms indepedent of $B'$ correspond to the ordinary PS theory with complex scalar bosons $\phi, \omega$ and two complex scalar fermions $\psi_1, \psi_2$. 
This ($B'$-independent) part is related to a disorder theory where a free complex scalar $\phi=\phi^{(1)}+i\phi^{(2)}$ interacts with a complex random field $h=h^{(1)}+ih^{(2)}$ as follows:
\begin{equation}\label{com-rfim}
S[\phi,h]=\int d^dx\Big[\tfrac12\,\pa\phi^\dg\pa\phi+\tfrac12\big(h^\dg\phi+h\,\phi^\dg\big)\Big]
=\sum_{I=1,2}\int d^dx\Big[\tfrac12(\pa\phi^{(I)})^2+h^{(I)}\phi^{(I)}\Big].
\end{equation}
The disorder is Gaussian, $\mathcal P(h)\propto\exp\!\big(-\tfrac1{2H}\!\int h^\dg h\big)$, i.e. $
\overline{h(x)}=0, \overline{h(x)\,h^\dg(y)}=2H\,\delta(x-y), \overline{h(x)\,h(y)}=0 $
so $h^{(1)},h^{(2)}$ are independent with variance $H$ each. If we include a quartic interaction $V(\phi^\dg\phi)=\lambda (\phi^\dg\phi)^2$, this would be a complex version of the RFIM \cite{Parisi:1979ka, Tarjus202510.21468/SciPostPhys.19.1.001} that flows to an interacting PS SUSY critical point with $V(\Phi^\dagger\Phi)\sim (\Phid\Phi)^2$. A standard way to compute disorder averaged observables and to understand the RG flow of such a theory is to introduce replicas, $\phi\to\phi_i$ ($i=1,\dots,n$), and average over the disorder, which gives the replica action
\begin{equation}\label{repl-action}
S_n=\int d^dx\Big[\sum_{i=1}^n\tfrac12\,|\pa\phi_i|^2-\tfrac H2\,\sigma_1^\dg\sigma_1\Big],
\qquad \sigma_1\equiv\sum_{i=1}^n\phi_i .
\end{equation}
Here $\phi_1$ is the replica whose correlators are measured, and $n\to0$ is taken at the end. To connect to SUSY it is useful to introduce a set of field transformations as shown in \cite{Kaviraj:2019tbg,Kaviraj:2020pwv}: $
\phi_1=\varphi+\tfrac12\omega, \phi_i=\varphi-\tfrac12\omega+\chi_i\quad(i=2,\dots,n)$  with the constraint $\sum_{i=2}^n\chi_i=0$. 
The complex field variables $\varphi, \omega, \chi_i$  are often called Cardy fields. In terms of them the replica action reads
\begin{equation}
    S_n=\int d^dx \Big[\frac 12(\pa\varphi^\dg\pa\omega+\pa\omega^\dg\pa\varphi)+\frac 12\sum_{i=2}^n|\pa\chi_i|^2
-\frac H2\omega^\dg\omega\;\Big]
\end{equation}
Following the same procedure as in the above papers, fermions are obtained in the $n\to 0$ limit by mapping the Gaussian path integral of $\chi$ to two complex fermions $\psi_1, \psi_2$. This essentially replaces $\sum_{i=2}^n|\pa\chi_i|^2$ (the only  term dependent on $\chi$) by the term $\pa\psi_1^\dg\pa\psi_1-\pa\psi^\dg_2\pa\psi_2$. So the action in terms of $\varphi, \omega$ and $\psi_1, \psi_2$ gives exactly the $B'$-independent terms in \eqref{eq:complex} under some suitable rescaling and choice of $H$.

Since we know how to write $\chi_i$ as replica fields, we can write all the terms in \eqref{eq:complex} in terms of replicas. 
Using this we find the $B'$-dependent terms to be (defining $s=\sigma_1-\phi_1$):
\begin{align}
\quad &-\tfrac{B'}{2}\big(\omega^\dg\varphi+\varphi^\dg\omega\big)
=-\tfrac{B'}{2}\Big(\phi_1^\dg\sigma_1+\sigma_1^\dg\phi_1-\sigma_1^\dg\sigma_1\Big),\label{eq:a}\\[3pt]
\quad &-\tfrac{B'^2}{8}\,\varphi^\dg\varphi
=-\tfrac{B'^2}{8}\Big(\phi_1-\tfrac12\sigma_1\Big)^\dg\Big(\phi_1-\tfrac12\sigma_1\Big),\label{eq:b}\\[3pt]
\quad &B'\,\psi_2^\dg\psi_2
=-\tfrac{B'}{2}\Big[\sum_{i\ge2}\phi_i^\dg\phi_i+s^\dg s\Big]
+\tfrac{B'}{4}\Big[\sum_{i\ge2}\big(\phi_i^2+\phi_i^{\dg2}\big)+s^2+s^{\dg2}\Big].\label{eq:c}
\end{align}
Clearly the $B'$ terms are not singlets under $S_n$ i.e. the replica symmetry. In the replica framework  such terms are added in order to compute disorder averages of products of observables \cite{Kaviraj:2019tbg,Kaviraj:2020pwv}. The relations are given by:
\begin{align}\label{disorder-avg-1}
   &\overline{\langle \phi(x)\phi^\dagger(y)\rangle} \Big|_{\text{dis}}=  \langle \phi_1(x)\phi_1^\dagger(y)\rangle\Big|_{\text{Replica}}\,, \quad  \overline{\langle \phi(x)\rangle\langle\phi^\dagger(y)\rangle}\Big|_{\text{dis}} = \langle \phi_1(x)\phi_2^\dagger(y)\rangle_{\text{Replica}}\nonumber\\
    &  \overline{\langle A(\phi,\phi^\dagger)\rangle} \Big|_{\text{dis}}=  \langle A(\phi_1,\phi_1^\dagger)\rangle\Big|_{\text{Replica}}\,, \quad  \overline{\langle A(\phi,\phi^\dagger)\rangle\langle B(\phi,\phi^\dagger)\rangle} \Big|_{\text{dis}}=  \langle A(\phi_1,\phi_1^\dagger)B(\phi_2,\phi_2^\dagger)\rangle\Big|_{\text{Replica}}\nonumber\\
     &  \overline{\langle A(\phi,\phi^\dagger)\rangle\langle B(\phi,\phi^\dagger)\rangle\langle C(\phi,\phi^\dagger)\rangle} \Big|_{\text{dis}}=   \langle A(\phi_1,\phi_1^\dagger)B(\phi_2,\phi_2^\dagger)C(\phi_3,\phi_3^\dagger)\rangle\Big|_{\text{Replica}}\,, \quad 
     \text{etc..}
\end{align}
Here $A, B, C$ denote various combinations of the fields $\phi, \phi^\dagger$. Let us illustrate the evaluation of a few disorder averaged 2-point functions with examples (defining $\mathcal{O}:= \phi^\dagger\phi$ and $\mathcal{O}_{ij}=\phi_i\phi_j^\dagger$)
\begin{align}\label{disorder-avg-3}
&\overline{\langle\mathcal{O}(x)\rangle\langle\mathcal{O}(y)\rangle}\Big|_{\text{dis}}=\langle \mathcal{O}_{11}(x)\mathcal{O}_{22}(y)\rangle\Big|_{\text{Replica}}\,,\quad 
\overline{\langle\phi(x)\phi(y)\rangle\langle\phi^\dagger(x)\phi^\dagger(y)\rangle}\Big|_{\text{dis}}=\langle \mathcal{O}_{12}(x)\mathcal{O}_{12}(y)\rangle\Big|_{\text{Replica}}\,,\nonumber\\
&\overline{\langle\phi(x)\phi^\dagger(y)\rangle\langle\phi^\dagger(x)\phi(y)\rangle}\Big|_{\text{dis}}=\langle \mathcal{O}_{21}(x)\mathcal{O}_{12}(y)\rangle\Big|_{\text{Replica}}\,.
\end{align}
The $B'$ terms in \eqref{eq:complex} are a specific combination of source terms for the above class of disorder averaged correlators. The associated disorder theory (e.g. a complex RFIM) is the one related to the PS theory given by the $B'$- independent terms.

\section{Dimensional reduction and a local defect}\label{sec:SM-DR}

In the main text we have discussed how local operators built from $\Phi$ in the magnetic Parisi-Sourlas theory undergo dimensional reduction, if we restrict their correlation functions on the $d-2$ submanifold $\mathcal{M}_{d-2}: y^a=0$. Any such restricted correlator is described by a $\hat{d}:=d-2$ dimensional action $S_{\hat{d}}$. This action describes a codimension 2 defect.

A particularly interesting case is when the dimensionally reduced theory $S_{\hat{d}}$ is at the critical point. E.g. in  eq. (29) of the main text if we have  $V(\phi)=\lambda\, |\phi|^4$, then there is an RG fixed point at $\lambda=\lambda_*\approx \frac{4}{5}\pi^2\epsilon$ when $\hat{d}=4-\epsilon$ with $\epsilon \ll 1$. This fixed point is  a conformal field theory, the well-known Wilson-Fisher CFT. The fixed point exists between $2<\hat{d}<4$. This means in the original disorder model in $4<d<6$ there is a special choice of disorder parameters (e.g. $m,\lambda$ in eq. (3) of the main text)  for which the dimensionally reduced theory on $\mathcal{M}_{d-2}$ becomes a CFT. 

Let us elaborate on what the last line implies. Consider that we have tuned the disorder parameters to reach a fixed point on $\mathcal{M}_{d-2}$ by DR. In the latter theory there are composite operators built from the local field $\phi$, which can be reorganized into primary operators $\widehat{\mathcal{O}}[\phi]_{\Delta,\ell}$ (where $\Delta$ is the scaling dimension and $\ell$ is a Lorentz spin label respectively) and their descendents. Correlation functions of  $\widehat{\mathcal{O}}[\phi]_{\Delta,\ell}$ have a well-defined action under conformal transformations. Now, each primary can be mapped to a $d$-dimensional local operator in the magnetic PS theory, eq. (12) of the main text, by the replacements
\be\label{uplift}
\mathcal{O}_{\Delta,\ell}(y)=\widehat{O}_{\Delta,\ell}[\phi\to \Phi](x^\mu\to y^a)\,.
\ee
But if the parameters $B, B'$ of the full theory are large (see eq. (19) and (20) of the main text), correlation functions of $\mathcal{O}_{\Delta,\ell}(y)$ should transform like CFT correlation functions when we restrict $y$ on $\mathcal{M}_{d-2}$. Therefore, there is a sector of local operators in the magnetic PS model that describes a local CFT on a codimension-2 surface i.e. a local conformal defect. 

The map \eqref{uplift} is different from what one expects in an uplift from a CFT$_{\hat{d}}$ to an PS SCFT$_d$ \cite{Trevisani:2024djr}, as the labels $\Delta, \ell$ do not indicate any special transformation property if $y$ is unrestricted. In the main text we discussed how correlation functions of local operators $\mathcal{O}(y)$ for general $y$ can be evaluated in perturbation theory. We showed in eq. (33) the explicit example of such a correlator in $d=2$. For general $d$ every term in that equation gets an additional factor of $I(x^{\mu})$ that comes from the contribution of the respective Feynman integral over the $\hat{d}$ dimensional coordinates. As a demonstration,  the  2-point function of $\mathcal{O}(y)=2^{-\frac 12}\Phi^\dagger\Phi$ in the SUSY-LLL limit 
evaluated to first order in perturbation theory has the form
\be\label{gend}
\langle\mathcal{O}(y_1)\mathcal{O}(y_2)\rangle=\frac{\sigma }{r^{2(d-4)}}+\tilde{\lambda}\,\sigma^{\frac 12}I(x)+O(\tilde{\lambda}^2)\,.
\ee
Here $\tilde{\lambda}=2\pi\lambda$ and  $\sigma=\exp (-\frac{B}{2}(|z_{12}^2|+\theta_{12}\thetab_{12}))$ like in main text, and $I(x)=\int_{|x|\ge \Lambda} d^{d-2} x_3 f(x_{13})f(x_{32})f(x_{31})f(x_{23})$ with $\Lambda$ being a UV cutoff in the $\hat{d}$ coordinates. The propagator $f(x_{12})$ was defined in eq. (28) of the main text. If we are at the fixed point under DR, the dependence on $\Lambda$ should go away (up to some trivial overall factor) as $\sigma\to 1$. It would be interesting to see if the forms of correlators like \eqref{gend} can be determined nonperturbatively and for generic $\sigma$.

\section{Correlators of (super-)currents}\label{sec:SM-currents}
One of the most interesting observables to compute are correlation functions of currents and stress-tensors. Since they contain both $\Phi$ and $X_{k}$ fields, they are more difficult to compute than correlators of only $\Phi, \Phi^{\dagger}$. However, using eq. (24) of the main text, we can rewrite such correlators in terms of $\Phi, \Phi^{\dagger}$ only. We are restricting ourselves to the lowest Landau level and set $B = B^{'}$. Expanding in a basis of Landau level eigenfunctions, and subsequently around small $(z,\zb)$ then makes it straightforward to evaluate these correlators. 

\subsection{Resumming \texorpdfstring{$X_{k}$}{Xk}}

In order to evaluate correlators involving $X_{k}$, it is useful to recognize that the covariant derivatives $D,\bar{D}$ act as ladder operators. Hence, we can define creation and annihilation operators as 
\begin{equation}
    a_k = D_k/\sqrt{B/2}\:, \quad a^{\dagger}_k = - \bar{D}_k /\sqrt{B/2}\:, \quad [a_k,a^{\dagger}_k\} = 1\:, \quad N_k = a^{\dagger}_k a_k\:, \quad N = N_z + N_{\theta}\:,
\end{equation}
where $N$ is the number operator and the commutator follows from the commutation relations for $\bar{D},D$. To expand $\mathcal{F} = 2 \lambda \Phi^{\dagger} \Phi^2$ in terms of Landau functions, we define projectors on the $n-$th Landau level as 
\begin{equation}\label{defPi}
    \Pi_n^z = \frac{1}{n!} a^{\dagger,n}_1 P_z a^n_1 \:, \quad  \Pi_n^\theta = \frac{1}{n!} a^{\dagger,n}_2 P_\theta a^n_2 = \{P_{\theta} , a^{\dagger}_2 P_{\theta} a_2 \}  \:, \quad \Pi_{n} = \Pi^{z}_n P_{\theta} + \Pi^{z}_{n-1} (1 - P_{\theta})\:,
\end{equation}
where $P_z, P_{\theta}$ are defined in eq. (22). The Landau level projectors are defined such that $\Pi_0^{z,\theta} = P_{z,\theta}$, and $\sum_n \Pi_n^{i} = 1$. Note that $\Pi_n^{\theta} = \{ \Pi^{\theta}_0 , \Pi^{\theta}_1\}$ and terminates after due to its Grassmann nature.

We can use the above projectors to define $X_k$. Its definition in eq. (24) in the main text is cumbersome to apply in practice, since it contains an infinite sum of products of covariant derivatives. This sum does not automatically terminate unless we expand in a suitable basis. The Landau levels provide such a basis since $D^{n+1}_k \psi_{n} =0$ if $\psi_{n}$ is an eigenfunction of the $n$-th Landau level. An expression of $X_k$ in terms of the Landau level projectors hence makes it possible to compute correlators involving $X_k$ level by level. Let us now obtain this alternative expression for $X_k$. Going back to eq. (21), we can write $X_k$ as $D_k Y$, such that
\begin{equation}
    - \frac{B}{2} N Y = - \sqrt{\alpha} (1 - P_{\text{susy}}) \mathcal{F}\,.
\end{equation}
This has the solution $Y = 2 (\sqrt{\alpha}/B) G \mathcal{F}$, with $G$ the reduced resolvent of $N$:
\begin{equation}
    G = \frac{1-P_{\text{susy}}}{N} = \int_{0}^{\infty} d\tau \, \Big(e^{-\tau N} - P_{\text{susy}} \Big)\,,
\end{equation}
where the last equality is Schwinger's proper time representation of $G$. 
Taking into account that $D_k P_{\text{susy}} = 0$, as discussed in the main text below eq. (22), we can write 
\begin{equation}
    X_k = D_k Y = \frac{\sqrt{\alpha}}{B/2} \int_{0}^{\infty} d\tau e^{-\tau (N+1)} D_k \mathcal{F} = \frac{\sqrt{\alpha}}{B/2} \int_{0}^{1} dt \, t^{N} D_k \mathcal{F}  \,,
\end{equation}
using the commutation relations for $a^{\dagger},a$ and setting $t = e^{-\tau}$. Since $\Pi_n$ projects on the $n$-th Landau level, and $N$ is the number operator, $t^{N}$ is the generating function for $\Pi_n$: $t^{N} = \sum_n t^n \Pi_n$. So expanding level by level is equivalent to expanding in powers of $t$. The one remaining obstacle is to find a closed-form expression for $t^{N_z}$, which we can obtain from an explicit expression for $\Pi_n^z$. Note that $t^{N_{\theta}}$ is already finite: $t^{N_{\theta}} = P_{\theta} + t (1 - P_{\theta})$. Let us start from \eqref{defPi} and observe that it is of the form $\mathcal{O} P \mathcal{O}^{\dagger}$, with $\mathcal{O} = (a^{\dagger})^n$. For an operator $\mathcal{O}$ with kernel $\mathcal{O}(z,w)$ we can then write:
\begin{align}
    \Pi_n^z (z,w) &= \mathcal{O}_z \bar{\mathcal{O}}_w P(z,w) = \frac{1}{n! (B/2)^n} (\partial_z - \frac{B}{4} \zb)^n (\partial_{\bar{w}} - \frac{B}{4} w)^n P(z,w)\:, \nonumber \\
    P_z(z,w) &= \sum_m \ket{\psi_{0,m}} \bra{\psi_{0,m}} = \sum_m \psi_{0,m} (z) \bar{\psi_{0,m}(w)} = \frac{B}{2 \pi} e^{-\frac{B}{4} (|z|^2 + |w|^2)} \sum_m \frac{((B/2) z \bar{w})^m}{m!}\:, \nonumber \\
    \psi_{0,m} (z) &= \sqrt{\frac{B}{2\pi}} \frac{(z\sqrt{B/2})^m}{\sqrt{m!}} e^{-\frac{B}{4} |z|^2}\:,
\end{align}
where we used the form of the LLL wavefunction $\psi_{0,m}$ and the fact that $P_z$ is a projector for the LLL. Performing the sum over modes $m$ we get:
\begin{align}
    P_z (z,w) &= \frac{B}{2\pi} e^{\frac{B}{2} z \bar{w} - \frac{B}{4} (|z|^2 + |w|^2)}\:, \quad 
    \Pi_n^z (z,w) = \frac{B}{2\pi} e^{\frac{B}{4}(z \bar{w} - \bar{z} w)} e^{-\frac{B}{4}|z-w|^2} L_n \Big(\frac{B}{2} |z-w|^2\Big)\:, \nonumber \\
    \mathcal{K}_{t^{N_z}} (z,w) &= \frac{B}{2\pi(1-t)} e^{\frac{B}{4} (z \bar{w} - \zb w)} \exp \Big[- \frac{B}{4} \frac{1+t}{1-t} |z-w|^2\Big]\:. \label{tExpr}
\end{align}
Here we used that for Laguerre polynomials $L_n(x)$ we can write $\sum_n t^n L_n(x) = e^{-x t/(1-t)}/(1-t)$. The last expression for $\mathcal{K}_{t^{N_z}}$ is also known as the Mehler kernel \cite{Mehler1866,Thangavelu1993}. For the fermionic part we have:
\begin{align}
    P_{\theta} (\theta,\theta^{'}) = \frac{1}{B/2} e^{\frac{B}{2} \theta \thetab^{'} - \frac{B}{4} (\theta \thetab + \theta^{'} \thetab^{'})}\:, \quad \mathcal{K}_{t^{N_{\theta}}} (\theta, \theta^{'}) = \frac{1-t}{B/2}  e^{\frac{B}{4} (\theta \thetab^{'} - \theta^{'}\thetab) - \frac{B}{4} \frac{1+t}{1-t} (\theta - \theta^{'})( \thetab - \thetab^{'})} \,.
\end{align}
Putting everything together, this results in the superprojector and -kernel
\begin{align}
    P_{\text{susy}} (y,y^{'}) = \frac{1}{\pi} e^{\frac{B}{2} y \bar{y}^{'} - \frac{B}{4} (|y|^2 + |y^{'}|^2 )}\,, \quad \mathcal{K}_{t} (y,y^{'}) = \frac{1}{\pi}  e^{\frac{B}{4} (y \bar{y}^{'} - y^{'}\bar{y}) - \frac{B}{4} \frac{1+t}{1-t} |y - y^{'}|^2}\:, \quad y \bar{y}^{'} = z \bar{w} + \theta \thetab^{'}\,.
\end{align}
We can finally write $X_k$ as

\begin{equation}
    X_k = \frac{\sqrt{\alpha}}{B/2}\int_0^1 dt \int d^{2|2} y^{'} \, \mathcal{K}_t (y,y^{'}) D_{k,y^{'}} \mathcal{F}(y^{'})\:. 
\end{equation}
Correlation functions can now be obtained by expanding in $t$. We give an example for the two-point function of currents $\langle J^{\zb} (y) J^{z} (0)\rangle$ below.

\subsection{One-point function of \texorpdfstring{$J$}{J}}

The one-point function of $J$ vanishes for all orders in $z,\zb$. This can be seen by considering the invariance of the model in the LLL under superrotations
\begin{align}
    z' &= z+ \epsilon \theta\:, \quad \theta' = \theta + \bar{\epsilon} z\:, \nonumber \\
    \bar{z}' &= \bar{z} - \bar{\epsilon} \bar{\theta}\:, \quad \bar{\theta}' = \bar{\theta} + \epsilon \bar{z}\:,
\end{align}
with $\epsilon, \bar{\epsilon}$ Grassmann odd variables. 
This leads to the following transformation of covariant derivatives:
\begin{equation}
    D_{\zb'} = D_{\zb} - \epsilon D_{\thetab}\:, \quad D_{\thetab'} = D_{\thetab} - \bar{\epsilon} D_{\zb}\:. 
\end{equation}
We can write the expansion of $X^a$ in eq. (24) schematically as:
\begin{equation}
    X_1 = K D_{\zb} (2\lambda \Phi^{\dagger} \Phi^2)\:, \quad X_2 = - K D_{\thetab}  (2\lambda \Phi^{\dagger} \Phi^2)\:, \quad K = \frac{2}{B} (N+1)^{-1} = \frac{2}{B} \int_{0}^1 dt \, t^{N}\:, \quad N = - \frac{1}{B/2} (D_z D_{\zb} + D_{\theta} D_{\thetab}) \:.
\end{equation}
The combination $D_z D_{\zb} + D_{\theta} D_{\thetab}$ is invariant under superrotations, hence $K$ is invariant. Therefore, at the origin, we find:
\begin{equation}
    \delta J^{\zb} = -\epsilon  J^{\thetab}\:, \quad \delta J^{\thetab} = - \bar{\epsilon} J^{\zb}\:,
\end{equation}
where $J^{\zb} = \bar{e}_i J^i = - \frac{i}{2} \Phi^{\dagger} X_1$.
Now we apply the Ward identity to the one-point function:
\begin{align}
    \delta y^c \partial_c \langle J^{\zb} (x) \rangle &= \langle \delta J^{\zb} (x) \rangle \nonumber \\
    \epsilon \Big(\theta \partial_z + \zb \partial_{\thetab}\Big) \langle J^{\zb}(x) \rangle &= -\epsilon \langle J^{\thetab} (x) \rangle = 0\:,
\end{align}
where the last equality comes from translation invariance, rendering the one-point function of $J^{\zb}$ a constant. Repeating this for other indices of $J^a$ leads to the conclusion that $\langle J^a (x) \rangle = 0$. 

\subsection{Two-point function of \texorpdfstring{$J$}{J}}

The two-point function of $J$ can depend on the position and does not vanish in the LLL limit. The invariance under superrotations can be used to find relations between the bosonic and fermionic parts of the supercorrelator $\langle J^a (x) J^b (0) \rangle$. We apply the Ward identity again, this time to the mixed current correlators $\langle J^z (x) J^\thetab (0) \rangle$ and $\langle J^{\zb} (x) J^{\theta} (0) \rangle$. We obtain:
\begin{align}
    &\epsilon \Big(\theta \partial_z + \zb \partial_{\thetab}\Big) \langle J^{\zb} (z,\zb) J^{\theta} (0) \rangle| = -\epsilon \Big[ \langle J^{\thetab} (z,\zb) J^{\theta} (0) \rangle - \langle J^{\zb} (z,\zb) J^{z} (0) \rangle \Big]_{z,\zb \to 0} \:, \nonumber \\
    &\bar{\epsilon} \Big(z \partial_{\theta} - \thetab \partial_{\zb} \Big) \langle J^{z} (z,\zb) J^{\thetab} (0) \rangle| = -\bar{\epsilon} \Big[ \langle J^{\theta} (z,\zb) J^{\thetab} (0) \rangle + \langle J^{z} (z,\zb) J^{\zb} (0) \rangle \Big]_{z,\zb \to 0} \:.
\end{align}
At the origin, for $(z,\zb)\to 0$ and $(\theta,\thetab)\to 0$, the l.h.s. vanishes and we are left with the relations
\begin{equation}
   \langle J^{\theta} (z,\zb) J^{\thetab} (0) \rangle = - \langle J^{z} (z,\zb) J^{\zb} (0) \rangle |_{z,\zb \to 0} \:, \quad   \langle J^{\thetab} (z,\zb) J^{\theta} (0) \rangle =  \langle J^{\zb} (z,\zb) J^{z} (0) \rangle |_{z,\zb \to 0}\,.
\end{equation}

Let us now use \eqref{tExpr} to compute the leading order contribution to the current two-point function. We will expand to the lowest order in the Landau levels, such that we are only keeping $\Pi_0 = P_{\text{susy}}$. We write $\langle J^{\zb} J^{z} \rangle$ as an 8-point function of $\Phi, \Phi^{\dagger}$:
\begin{align}
    \langle J^{\zb} (y_1) J^{z} (y_2) \rangle &= \frac{1}{4} \langle \Phi^{\dagger}X_1  (y_1)  X^{\dagger}_{1} \Phi (y_2) \rangle = \frac{1}{4} [\mathcal{O}_{y_1}] [\bar{\mathcal{O}}_{y_2}] \langle \Phi^{\dagger} (y_1^{'}) \Phi^{\dagger} \Phi^2 (y_1) (\Phi^{\dagger})^2 \Phi (y_2) \Phi (y_2^{'}) \rangle \:,
\end{align}
where $[\mathcal{O}_x]$ are the actions of $\int t^N D_1$ on $\Phi^{\dagger} \Phi^2(x)$, and we have used point-splitting to distinguish the fields $\Phi, \Phi^{\dagger}$ from $X_1,X^{\dagger}_1$. At leading order, the correlator is given by Wick contractions of the fields, keeping in mind that contractions inside $X,X^{\dagger}$ vanish. The Wick contractions correpsond to propagators of $\Phi, \Phi^{\dagger}$, which can be computed in DR as explained in the main text. Let us write the propagator given in eq. (27) in the main text as $\langle \Phi^{\dagger} (y_1) \Phi (y_2) \rangle  = \mathcal{I}_{y_1,y_2}$ for brevity. Note that in our nonrelativistic case, there is a separate time-dependent factor which we will denote by $C_t \equiv \langle \Phi^{\dagger} (t,y_1 = 0) \Phi (t, y_2 = 0)$ \cite{Kaviraj:2024cwf}. Then we get: 
\begin{align}
    &\langle J^{\zb} (y_1) J^{z} (y_2) \rangle = \frac{1}{2} [\mathcal{O}_{y_1}] [\bar{\mathcal{O}}_{y_2}] \Big[ \langle \wick{ \c3 \Phi^{\dagger} (y_3) \c2 \Phi^{\dagger} \c1 \Phi^2 (y_1) \c1 (\Phi^{\dagger})^2 \c2 \Phi (y_2) \c3 \Phi (y_4) }\rangle +  \langle \wick{ \c2 \Phi^{\dagger} (y_3) \c3 \Phi^{\dagger} \c1 \Phi^2 (y_1) \c1 (\Phi^{\dagger})^2 \c2 \Phi (y_2) \c3 \Phi (y_4) }\rangle \label{eq:wickcontr} \\
    &\qquad + 2 \langle \wick{ \c2 \Phi^{\dagger} (y_3) \c3 \Phi^{\dagger} \c2 \Phi^2 \c1 (y_1) (\c1 \Phi^{\dagger}\c2)^2 \c3 \Phi (y_2) \c2 \Phi (y_4) }\rangle \Big] \:, \nonumber \\
    &[\mathcal{O}_{y_1}] [\bar{\mathcal{O}}_{y_2}]  \langle \wick{ \c3 \Phi^{\dagger} (y_3) \c2 \Phi^{\dagger} \c1 \Phi^2 (y_1) \c1 (\Phi^{\dagger})^2 \c2 \Phi (y_2) \c3 \Phi (y_4) }\rangle  = \mathcal{I}_{y_3 y_4} \int_{0}^1 dt_1 dt_2 \int d^{2|2} y^{'}_1 d^{2|2} y^{'}_2 \mathcal{K}_{t_1} (y_1,y^{'}_1) \bar{\mathcal{K}}_{t_2} (y^{'}_2,y_2)  D_{1,y^{'}_1} \bar{D}_{1,y^{'}_2} \mathcal{I}_{y^{'}_1 y_2} \mathcal{I}_{y^{'}_2 y_1}^2 \nonumber \\
    &\qquad = \mathcal{I}_{y_3 y_4} \int_{0}^1 dt_1 dt_2 \int d^{2|2} y^{'}_1 d^{2|2} y^{'}_2 \mathcal{K}_{t_1} (y_1,y^{'}_1) \bar{\mathcal{K}}_{t_2} (y^{'}_2,y_2) \frac{B}{2}\Big(1 - \frac{B}{2} |w_1 - w_2|^2 \Big)\mathcal{I}_{y^{'}_1 y^{'}_2} \mathcal{I}_{y^{'}_2 y^{'}_1}^2 \nonumber \\
    &\qquad \overset{t_1,t_2 \to 0 }{\Rightarrow} \mathcal{I}_{y 0}  \int  d^{2|2} y^{'}_1 d^{2|2} y^{'}_2  \mathcal{K}_{0} (y,y^{'}_1) \bar{\mathcal{K}}_{0} (y^{'}_2,0)  \frac{B}{2}\Big(1 - \frac{B}{2} |w_1 - w_2|^2 \Big)\mathcal{I}_{y^{'}_1 y^{'}_2} \mathcal{I}_{y^{'}_2 y^{'}_1}^2 \nonumber \\
    &\qquad = \mathcal{I}_{y 0}  \frac{2^3 \alpha \lambda^2}{B\pi^2} f^3(x^{m}) C_t^3 \int  d^{2|2} y^{'}_1 d^{2|2} y^{'}_2  \Big(1 - \frac{B}{2} |w_1 - w_2|^2 \Big) \exp \frac{B}{2} \Big[z \bar{w}_1 - \frac{1}{2}|z|^2 - 2|w_1|^2  - 2 |w_2|^2+ 2 w_1 \bar{w}_2 + w_2 \bar{w}_1 \nonumber \\
    &\qquad + \theta^{'}_2 \thetab^{'}_1 + 2 \theta^{'}_1 \thetab^{'}_2 - 2 (\theta^{'}_1 \thetab^{'}_1 + \theta^{'}_2 \thetab^{'}_2) + \theta \thetab^{'}_1 - \frac{1}{2} \theta \thetab \Big] \nonumber \\
    &\qquad = \mathcal{I}_{y 0}  \frac{4B \alpha \lambda^2}{\pi^2} f^3(x^m) C_t^3 e^{-\frac{B}{4} \theta \thetab} \int  d^{2} w_1 d^{2} w_2  \Big(1 - \frac{B}{2} |w_1 - w_2|^2 \Big) \exp \frac{B}{2} \Big[z \bar{w}_1 - \frac{1}{2}|z|^2 - 2|w_1|^2  - 2 |w_2|^2+ 2 w_1 \bar{w}_2 + w_2 \bar{w}_1  \Big] \nonumber \\
     &\qquad = \mathcal{I}_{y 0}  \frac{4 B \alpha \lambda^2}{\pi} f^3(x^{m}) C_t^3 \int d^2 w_1 \frac{1}{2B}  e^{\frac{B}{2} \Big(- |w_1|^2  + z \bar{w}_1\Big)} e^{ - \frac{B}{4}|y|^2 } =  \frac{4 \alpha \lambda^2}{B}  f^4(x^{m}) C_t^4 e^{ - \frac{B}{2}|y|^2 }\:,
\end{align}
where $t_1,t_2 \to 0$ indicates that we are expanding up to the lowest Landau level and keeping only $t_{1,0}, t_{2,0} = 1$, which means all the dependence on $t$ drops out and the integral becomes trivial. We have also taken the point-splitting limit $y_{3,4} \to y_{1,2}$, and set $y_2 \to 0,y_1 \to y$ by translational invariance for simplicity. The coordinates $x^m$ on which $f$ depends are the transverse coordinates to the complex plane $(z,\zb)$, and $f=1$ in $d=2$. The computations are reduced to computing gaussian integrals, which can be easily evaluated.
The other Wick contractions in \eqref{eq:wickcontr} are computed similarly, and we obtain
\begin{equation}
    \langle J^{\zb} (y) J^{z} (0) \rangle = \frac{2 \alpha \lambda^2}{B} f^4 (x^{m}) C_t^4 \Big(e^{-\frac{B}{2}|y|^2} - \frac{B}{4} |z|^2 e^{-\frac{B}{4} |y|^2}   \Big) + \frac{8 \alpha \lambda^2}{9 B} f^2 (x^{m}) f^2 (0) C_t^2 C_0 \Big(3 - \frac{B}{2} |z|^2 \Big)e^{-\frac{B}{6} |y|^2} + \text{ higher LL} \,. \label{eq:jjcorr}
\end{equation}
The higher Landau level corrections can be obtained by keeping higher-order terms in $t$. Further corrections to \eqref{eq:jjcorr} come from considering interaction terms instead of only Wick contractions. 

Another way to obtain the two-point function of $J$ is by writing it as a disorder average, which are the observables which one could in principle extract from experiment. The connection between correlators in the magnetic PS model and disorder averages is explained in section~\ref{sec:SM-sym} above.

\end{document}